# Spectral-shape detection limits in full-spectrum and region-of-interest Rutherford backscattering channeling analysis

*ChienHsu Chen[a,*], Yue-Min Lin[b], ChienPing Lee[b]*

[a] Nuclear Science and Technology Development Center, National Tsing Hua University, Hsinchu 30013, Taiwan

[b] Department of Electronics Engineering and Institute of Electronics, National Chiao Tung University, Hsinchu 30010, Taiwan

Correspondence: ChienHsu Chen, achchen@mx.nthu.edu.tw, akiracc@gmail.com

## Abstract

We establish a count-matched framework for conditional spectral-shape detection in Rutherford backscattering spectrometry in channeling geometry (RBS/C), using 15 archival GaAsSb/GaAs scans. After Holm adjustment, 103 of 105 pairwise comparisons reject the shared-shape plug-in multinomial null. A diagnostic fixed-margin comparison yields raw p-values of 0.476 for full-spectrum Jensen–Shannon divergence (JS) and $2.75 \times 10^{-4}$ for three regions of interest (ROIs) plus their complement. A synthetic benchmark generates 3,000 power curves and 27,600 rejection-rate estimates; 939 and 910 of 2,400 non-affine curves attain 80% and 90% power, respectively. Directional filters enhance matched-signal detection, whereas full-spectrum omnibus tests detect unseen redistribution and instrument-like deformation. Mixture weighting increases single-ROI detection from 10.2% to 100% in a severely count-imbalanced synthetic case. These results establish signal-dependent sampled detection boundaries, guiding statistical method selection and count-budget planning.

Keywords: Rutherford backscattering; ion channeling; spectral shape; detection power; counting statistics; region of interest.

## 1. Introduction

Rutherford backscattering spectrometry in channeling geometry (RBS/C) probes crystalline structure through the dependence of backscattered yield on incident direction. Conventional angular scans are commonly reduced to integrated yields in selected energy regions [1]. Such curves provide powerful structural diagnostics when exposure, energy and angle are calibrated. Recording the complete multichannel analyzer (MCA) spectrum at each scan coordinate opens a complementary route: spectral redistribution within conventional windows becomes accessible, and new analysis windows can be defined retrospectively.

Recent advances in ion-beam analysis have expanded the scope of statistical spectral interpretation. Two-dimensional channeling-pattern fitting enables lattice-location studies [2], while self-consistent multi-geometry RBS analysis [3], traceable measurement and electronics calibration [4,5], and count-noise-informed spectral dimension reduction [6] strengthen quantitative characterization. Statistical detection-limit theory [7], method-specific gamma-ray detection limits [8], nuisance-rejecting ROI statistics [9] and low-count two-dimensional Poisson spectral analysis [10] provide a foundation for extending these capabilities to scan-coordinate–channel RBS/C spectra. A central practical question is how the chosen spectral representation and decision statistic jointly determine the smallest detectable change at a specified count budget.

Information retention and statistical power provide complementary criteria for designing an RBS/C analysis. A full-spectrum omnibus statistic can respond to a broad range of spectral changes, while an appropriately selected ROI or directional test concentrates sensitivity on a particular alternative. Their complementary operating regimes motivate a quantitative comparison that includes unexpected redistribution and instrument-like deformation alongside matched signals.

Here we establish a systematic, experimentally anchored benchmark of signal-dependent spectral-shape detectability in RBS/C. Our approach combines count-matched tests of archival measured spectra with a dense count-budget–amplitude map, paired comparisons of decision statistics, and a targeted decomposition of count and mixture weighting. By separating the effects of representation, counting statistics, signal direction and instrumental nuisance, the framework provides quantitative guidance for extracting useful information from complete recorded spectra and selecting efficient tests for a specific detection task.

## 2. Materials and methods

### 2.1. Experimental background and archival provenance

The spectra analyzed here originate from the experimental campaign associated with our earlier study of GaAsSb/GaAs compositional grading [11]. That study reports molecular beam epitaxy on (001) n-type GaAs, a 200 nm GaAs buffer, and GaAsSb layers of 10–200 nm grown at 500 °C. RBS used 4.1 MeV $C^{2+}$ with a 160° scattering angle. Published RBS and X-ray reciprocal-space mapping (RSM) analyses establish the material context of compositional grading and lattice relaxation. Building on this experimental foundation, the present work extracts a distinct statistical contribution from the archival RBS/C spectra. X-ray diffraction and RSM results are cited from Ref. [11]; the current analysis uses the archived ion-beam data exclusively. The reported campaign conditions describe the original experimental context.

The archive contains 15 historical RBS/C detail/angle file pairs associated with the nominal 30 nm GaAsSb series in that campaign. Labels S01–S15 identify the recovered source file pairs. Each raw detail file contains integer counts in 2,000 MCA channels per recorded position, and its paired angle file supplies the exported coordinate sequence. The analysis retains the original numerical scan coordinates and zero-based MCA channel indices (0–1999) throughout, preserving a common basis for the statistical comparison.

S01 provides a provenance check: its original 61-row matrix contains 70,476,093 counts and three all-zero rows (export coordinates −0.3, +0.7 and +2.1). A derived Origin project contains three separately stored reference spectra at those positions. We use the original integer counts, retain zero rows in the source record and exclude them only from conditional comparisons that require positive row totals. Supplementary Section S1 details the count and source audit.

All 15 source file pairs were verified against archived member hashes and losslessly exported as integer matrices. Their full recorded scan totals range from 195,035 to 81,725,186 (approximately 419-fold). The matrices contain 1,695 recorded positions, 1,692 with positive totals. Pairwise comparisons use common positive positions in the exported interval −3 to +3: 58 rows for the 14 pairs involving S01 and 61 for the other 91 pairs. Six diagnostic pairs selected during exploratory analysis provide a diverse set of count distributions for the synthetic benchmark (Table 1).

**Table 1. Diagnostic templates at their original matched count budgets. Frozen ROI endpoints are inclusive zero-based channel indices.**

| Pair | Rows | Total A | Total B | Min. row A/B | Trained ROI |
| --- | --- | --- | --- | --- | --- |
| S08/S09 | 61 | 195,262 | 195,985 | 1,860 / 1,829 | 1000–1099 |
| S08/S10 | 61 | 195,262 | 195,035 | 1,860 / 1,794 | 1000–1099 |
| S09/S10 | 61 | 195,985 | 195,035 | 1,829 / 1,794 | 1000–1099 |
| S05/S06 | 61 | 72,434,391 | 81,725,186 | 106 / 749,090 | 1000–1249 |
| S12/S13 | 61 | 623,558 | 677,931 | 8,849 / 10,344 | 1000–1099 |
| S01/S02 | 58 | 70,476,093 | 621,034 | 688,390 / 5,365 | 1100–1249 |

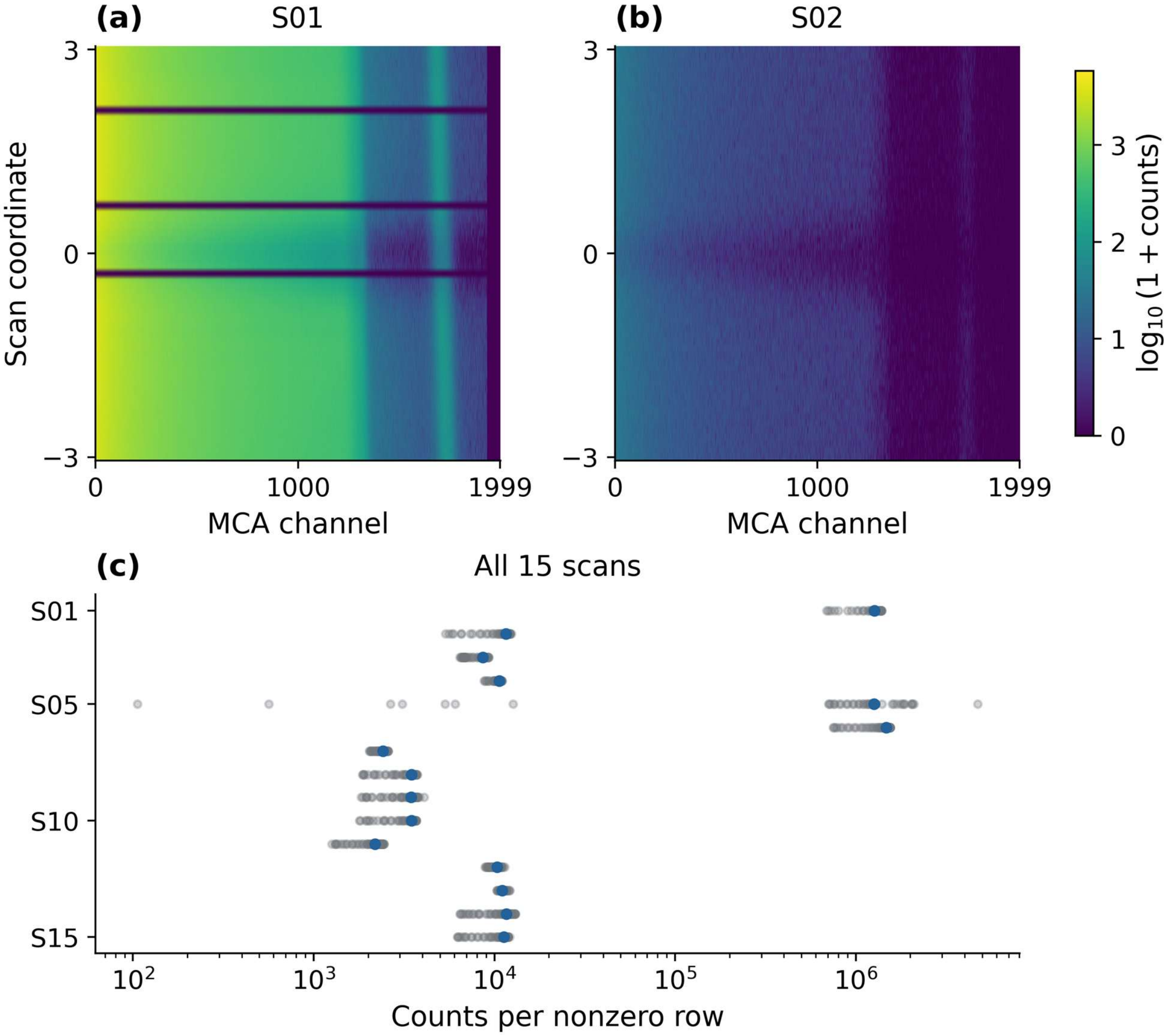

**Figure 1. Original raw-count maps of S01 and S02 over the common export interval −3 to +3 on a shared $\log_{10}$(1 + counts) display scale, and positive-row counts within that interval across the 15 archival scans. Blue markers in (c) show the median of the positive-row counts. The three original all-zero S01 rows are retained. Scan coordinates and MCA indices are uncalibrated.**

## 2.2. Conditional shapes and spectral representations

At common positive scan coordinate t, let $a_{tk}$ and $b_{tk}$ be the two observed count vectors and $nA_t$ and $nB_t$ their totals. Define $P_{tk} = a_{tk}/nA_t$ and $Q_{tk} = b_{tk}/nB_t$. Conditional normalization isolates spectral redistribution from absolute row-yield variation. Each ROI is paired with its complement so that the analysis compares spectral fractions at a fixed row total. This fraction-based representation complements conventional charge- or random-yield-normalized angular curves. The Jensen–Shannon (JS) divergence [12], in nats, is defined as follows:

$$J(P,Q) = ½\, DKL(P \| M) + ½\, DKL(Q \| M), \quad M = (P + Q)/2. \qquad (1)$$

$$TJS = (1/m) \Sigma_t J(P_t,Q_t). \qquad (2)$$

Here m is the number of common positive coordinates; zero-probability terms contribute zero. The primary test weights coordinates equally. Coordinate pooling and channel aggregation contract JS under the corresponding fixed transformations (Supplementary Fig. S1), providing an information-retention diagnostic. The finite-count power comparison uses a separately calibrated null for each representation.

The main full-spectrum representation, Full50, retains the entire 0–1999 channel range in 40 disjoint bins of 50 channels. The fixed single ROI comprises [1000,1250) plus its complement. Three ROI comprises [500,1000), [1000,1250), [1250,1500) plus the remaining channels as a fourth group. A trained single ROI plus complement is frozen from the earlier synthetic study. All intervals are zero-based and half-open. Every representation retains the total counts of each row, though within-group channel resolution is lost. For measured-data binning sensitivity we additionally use 25 and 100 channels per bin.

The trained ROI was selected separately for each diagnostic pair from 12 candidate windows using independent simulated training data: 1,024 null draws and 256 draws per non-instrumental training alternative, ranking candidates by mean training power with a fixed tie rule. The resulting windows in Table 1 are frozen across all count budgets and test amplitudes. This signal-informed comparator provides a demanding alternative to fixed-window analysis.

### 2.3. Count-matched nulls for measured scans

Under the shared-shape null at coordinate t, estimate the common probability vector as $\hat{p}_t = (a_t + b_t)/(nA_t + nB_t)$. The first null generates two independent multinomial vectors at the observed row totals and computes Eq. (2). The primary family comprises all 105 pairs with 50-channel bins and $B = 8,192$ replicates per pair; 25- and 100-channel sensitivity analyses use 2,048 replicates. For h simulated scores at least as large as observed, the reported tail estimate is $(h + 1)/(B + 1)$ [13]. The plus-one convention avoids numerical zero but does not make a fitted-probability plug-in test exact. Holm [14] and Bonferroni adjustment are applied to the primary 105-pair family, conditional on validity of the marginal null model. The pairs share scans and are not independent experiments.

A complementary fixed-margin conditional null is applied to the six diagnostic pairs. At each coordinate, the pooled bin totals $c_t = a_t + b_t$ and row totals are fixed. Conditional on equal shape and exchangeability within that row, $a*_t$ has a multivariate hypergeometric distribution with category totals $c_t$ and draw size $nA_t$; $b*_t = c_t - a*_t$. The unknown shared probability vector cancels, enabling a direct conditional comparison. We generate 65,536 tables per pair, reuse each draw for Full50, single ROI and three ROI, and estimate raw upper-tail probabilities by Monte Carlo. The six pairs form a retrospectively selected diagnostic set.

Hypothetical Dirichlet–multinomial variance inflation and a separate copula coupling of coordinate-level JS scores quantify sensitivity to departures from the independent count model. These controlled sensitivity parameters characterize possible effects of additional variability. The 106-count S05 row remains in the main analysis (Supplementary Section S2).

### 2.4. Dense synthetic benchmark

A common generator for each diagnostic pair uses the pooled 50-channel row probabilities $p_t = (a_t + b_t)/(nA_t + nB_t)$. For count multiplier s, the original positive row totals on each side are scaled separately, rounded to the nearest integer and bounded below by one. This preserves the experimentally observed count imbalance and within-scan heterogeneity in the synthetic designs. Null draws use independent multinomial samples on both sides from $p_t$. Under an alternative, A remains sampled from $p_t$ while B is sampled from a perturbed probability vector $q_t$. Identical replicate count tables are supplied to every representation and statistic, enabling a controlled same-sample comparison against the known pooled generator.

**Table 2. Dense benchmark design. Calibration and evaluation use independent draws; methods share the same evaluation tables.**

| Factor | Settings |
| --- | --- |
| Pair templates | Six; Table 1 |
| Count multiplier s | 0.1, 0.25, 1, 4, 10 |
| Amplitude $\varepsilon$ | 0.001, 0.002, 0.004, 0.008, 0.015, 0.02, 0.04, 0.08, 0.16 |
| Perturbations | Within ROI, between ROI, mixed, affine nuisance, unseen redistribution |
| Representations | Full50, single ROI, three ROI, trained ROI |
| Statistics | JS, $G^2$, MFwithin, MFbetween, MFmixed |
| Calibration / test | 4,096 independent null calibration draws per design; 1,024 independent test draws per null or alternative |
| Design totals | 30 count designs; 1,350 alternatives; 27,600 rates; 96,600 same-replicate contrasts |
| Power targets | 0.80 and 0.90; nominal per-test $\alpha = 0.05$ |

For a transfer from donor bins D to receiver bins R, a fraction $\varepsilon$ of the donor mass is removed proportionally from D and placed in R proportionally to the receiver distribution (uniformly within R if its initial mass is zero). The within-ROI alternative moves mass from [1000,1100) to [1100,1250); the between-ROI alternative transfers from [1000,1250) to [500,1000). Mixed combines the within transfer at $\varepsilon$ with transfer from [1250,1500) to [500,1000) at $\varepsilon/2$. Unseen moves mass from [250,500) to [1500,1750); these bins remain outside all frozen ROIs, including the trained windows. This perturbation is deliberately not used to define any directional filter.

For the affine nuisance control, the original 40-bin index k is mapped to $d(k) = (k - 19.5)(1 + \varepsilon/4) + 19.5 + 2.5\varepsilon$, clipped to [0,39], with mass split linearly between adjacent destination bins. This controlled axis deformation models an instrument-like shift and rescaling. All transformations conserve row probability. To compare spectral perturbations with different amplitude definitions, we additionally record mean-token total variation:

$$TV = (1/2m) \Sigma_t \Sigma_k |q_{tk} - p_{tk}|. \tag{3}$$

## 2.5. Test statistics

The likelihood-ratio homogeneity statistic $G^2$ uses the count-weighted pooled empirical distribution $\hat{M}_t = (a_t + b_t)/(nA_t + nB_t)$ at each coordinate:

$$G^2 = 2 \Sigma_t [nA_t \, DKL(P_t \| \hat{M}_t) + nB_t \, DKL(Q_t \| \hat{M}_t)]. \tag{4}$$

$G^2$ incorporates the coordinate-level count totals and the relative mixture weights of the two spectra, complementing the equal-coordinate JS test. Both are calibrated directly by simulation to accommodate heterogeneous row totals and sparsely populated bins.

For each of the four representations, three one-sided matched-filter scores (MF) are constructed from the known within, between and mixed generator changes at reference $\varepsilon = 0.02$. Let $r_t$ denote the aggregated null probabilities and $\delta_t$ the corresponding aggregated template difference. The unnormalized weights are $w_{tk} = \delta_{tk}/[r_{tk} (1/nA_t + 1/nB_t)]$ for positive $r_{tk}$, and zero on unsupported bins. Differences below $10^{-15}$ in absolute value are set to zero to avoid floating-point-only responses for invariant partitions. Define

$$V_0 = \Sigma_t (1/nA_t + 1/nB_t)[\Sigma_k r_{tk} w_{tk}^2 - (\Sigma_k r_{tk} w_{tk})^2], \tag{5}$$

$$TMF = \Sigma_t \Sigma_k w_{tk}(Q_{tk} - P_{tk})/\sqrt{V_0}, \text{ if } V_0 > 0. \tag{6}$$

A zero-variance direction gives score zero for every draw. All three filters are reported separately with their own calibration. The oracle-direction design quantifies the sensitivity attainable with a known direction and the consequences of direction mismatch. Joint selection among the three filters requires its own calibrated decision rule; a complementary benchmark in Section 2.7 evaluates such a template bank.

## 2.6. Calibration, evaluation and detection boundaries

For each count design, 4,096 independent null calibration scores are generated for every representation and statistic. Test scores are evaluated by conservative rank $p = (1 + \text{number of calibration scores} \geq \text{test score})/4{,}097$; rejection is $p \leq 0.05$. A randomized treatment of ties using a shared independent uniform variate is retained as a sensitivity analysis, but the primary results use conservative ranks. Null and each of the 45 alternative conditions receive 1,024 independent test replicates. The total is 122,880 calibration and 1,413,120 evaluation draws of count tables. Because each table yields 20 scores, the reported 27,600 rates comprise 600 held-out null and 27,000 alternative results.

For each rejection rate, a pointwise 95% Wilson interval [15] describes finite test-replicate uncertainty conditional on the realized calibration. For two methods applied to the same test data, the difference in power is the mean of the replicate-level rejection-indicator differences ($-1$, $0$, $+1$); its Monte Carlo standard error is the sample standard deviation of those differences divided by the square root of the number of replicates. Pairwise contrasts compare the five statistics within each representation and the four representations within each statistic. There are 96,600 such contrasts, not independent experiments. Calibration uncertainty is not fully represented by the pointwise intervals.

For fixed pair, count multiplier, scenario, representation and statistic, the sampled boundary at target $\tau$ is the smallest tested $\varepsilon$ at which the estimated rejection rate is at least $\tau$ ($\tau = 0.80$ or $0.90$). We separately record the first point at which its Wilson lower limit reaches $\tau$, the preceding sampled amplitude when available, and any later downward crossings. Curves below $\tau$ throughout the grid are classified as not reached. This discrete mapping retains the directly evaluated operating points, including unresolved boundaries and nonmonotonic estimates, without interpolation or extrapolation.

## 2.7. Complementary benchmark and weighting ablation

The complementary four-budget benchmark used the same six source templates at $s = 0.1$, 0.3, 1 and 3, with $\varepsilon = 0.004$, 0.02 and 0.08. It compares JS, $G^2$ and a jointly calibrated maximum of three directional scores rather than the individually calibrated filters in Table 2. The offbank perturbation in this benchmark differs from the dense unseen redistribution. Neither benchmark is pooled with the other. The 1,440 non-null $G^2$/JS comparisons use two-sided exact McNemar tests conditional on realized calibration, with one retrospective Holm family. Fixed-amplitude count requirements are defined by the first sampled multiplier attaining the specified power. Full details, additional rates and negative controls are in Supplementary Section S3.

The relative influence of scan-mixture weights and coordinate-count weights was investigated in a retrospective, bounded extension of the four-budget benchmark. For each coordinate, let $N_t = nA_t + nB_t$ and $w_t = nA_t/N_t$. For $0 < u < 1$ define the weighted divergence $J_u(P,Q) = u\,DKL(P \| uP + (1 - u)Q) + (1 - u)\,DKL(Q \| uP + (1 - u)Q)$. Four tests form a $2 \times 2$ operational comparison: equal-coordinate $J_{1/2}$; $N_t$-weighted $J_{1/2}$; equal-coordinate $Jw_t$; and $N_t$-weighted $Jw_t$, which is $G^2$ up to a positive design-specific scale factor. The two $N_t$-weighted averages divide by $\Sigma_t N_t$. The implementation retains the original $G^2$ scaling for exact endpoint comparison. Each statistic uses its own conservative rank calibration.

The selected designs are all six source pairs at original counts and the three additional S05/S06 multipliers 0.1, 0.3 and 3. Each design retains 4,095 calibration draws and 1,024 test replicates for the null and the five original alternatives at $\varepsilon = 0.08$. The archived baseline probabilities, row totals, ROI partitions, Philox seeds and chunk ordering are reused to regenerate exactly the designated count tables; the original JS and $G^2$ scores and rejection indicators are compared to their archived counterparts. The 864 rates (144 null and 720 alternative rates) use identical count tables across four statistics and four representations. Six same-sample contrasts per representation give 1,296 paired comparisons, of which 1,080 non-null comparisons comprise one retrospective Holm family. The design isolates implemented weighting choices, not independent material mechanisms; changing mixture weight also changes the local divergence scale.

The dense benchmark and targeted extension used reproducible multinomial sampling and archived seeds; independent sequential-binomial sampling and score replay tested numerical consistency (Supplementary Section S4). The research workflow used ChatGPT (OpenAI; Astra, the author-reported model designation for the research phase; GPT-6.2 for the present manuscript revision) and Codex CLI (OpenAI) to assist research planning, implementation, numerical analysis and visualization. The figures are deterministic plots of the archived source counts and specified simulations, rendered with Python/Matplotlib. The algorithms, inputs, seeds and outputs are retained for verification.

# 3. Results

## 3.1. Measured spectral differences and representation-dependent inference

The count range is highly heterogeneous (Fig. 1 and Table 1). For S05/S06, one shared coordinate contains 106 counts in A and 1,548,333 in B, despite large scan totals. At 50 channels per bin, coordinate pooling reduces observed JS by a pairwise median of 47.3%. For S01/S02, Full50, three ROI and single ROI yield observed JS of $1.02 \times 10^{-3}$, $2.50 \times 10^{-4}$ and $1.60 \times 10^{-5}$ nats, respectively. Binning sensitivity and rank changes are presented in Supplementary Table S1 and Figs. S1 and S2.

All 105 primary observed JS scores exceed their matched plug-in null means (Fig. 2). Holm and Bonferroni reject 103 and 101 comparisons, respectively, under the stipulated model. In 101 pairs, the observed statistic exceeds all null draws, yielding a Monte Carlo tail estimate of 1/8193. S08/S09 and S08/S10 are the two Holm non-rejections and provide informative cases for the subsequent representation comparison.

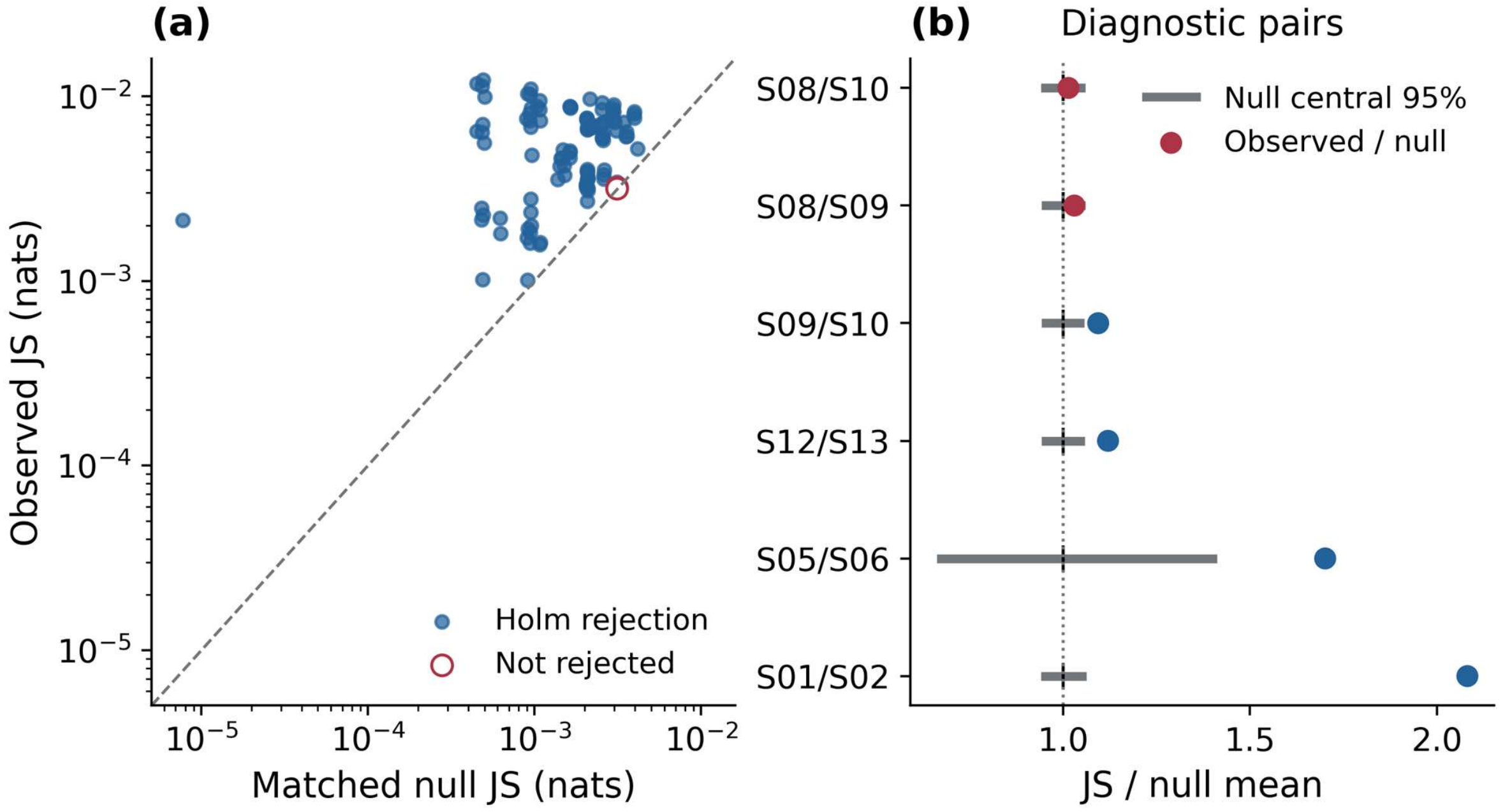

**Figure 2. (a) Full50 observed JS compared with matched plug-in multinomial null means for all 105 pairs. (b) Diagnostic pairs normalized by their own null means; bars show central 95% null simulation intervals, not uncertainty intervals for physical parameters. All pairs reuse source scans.**

The fixed-margin analysis shows four Full50 raw p-values below 0.05. For S08/S10, however, the same counts and the same conditional tables give $p = 0.476$ (Full50), 0.0867 (single ROI) and $2.75 \times 10^{-4}$ (three ROI; 17 exceedances). A smaller observed divergence in a reduced representation can provide stronger evidence against its own null (Fig. 3, Table 3). These are exploratory, unadjusted results for six retrospectively selected pairs.

**Table 3. Measured diagnostic pairs: model- and representation-dependent raw Monte Carlo tail estimates.**

| Pair | Plug-in Full50 p | Fixed-margin Full50 p | Fixed-margin 3ROI p |
| --- | --- | --- | --- |
| S08/S09 | 0.154 | 0.292 | 0.0303 |
| S08/S10 | 0.314 | 0.476 | $2.75 \times 10^{-4}$ |
| S09/S10 | $6.10 \times 10^{-4}$ | $4.32 \times 10^{-3}$ | $1.53 \times 10^{-5}$ |
| S05/S06 | $7.32 \times 10^{-4}$ | $8.24 \times 10^{-4}$ | $1.14 \times 10^{-3}$ |
| S12/S13 | $1.22 \times 10^{-4}$ | $1.53 \times 10^{-5}$ | $1.53 \times 10^{-5}$ |
| S01/S02 | $1.22 \times 10^{-4}$ | $1.53 \times 10^{-5}$ | $1.53 \times 10^{-5}$ |

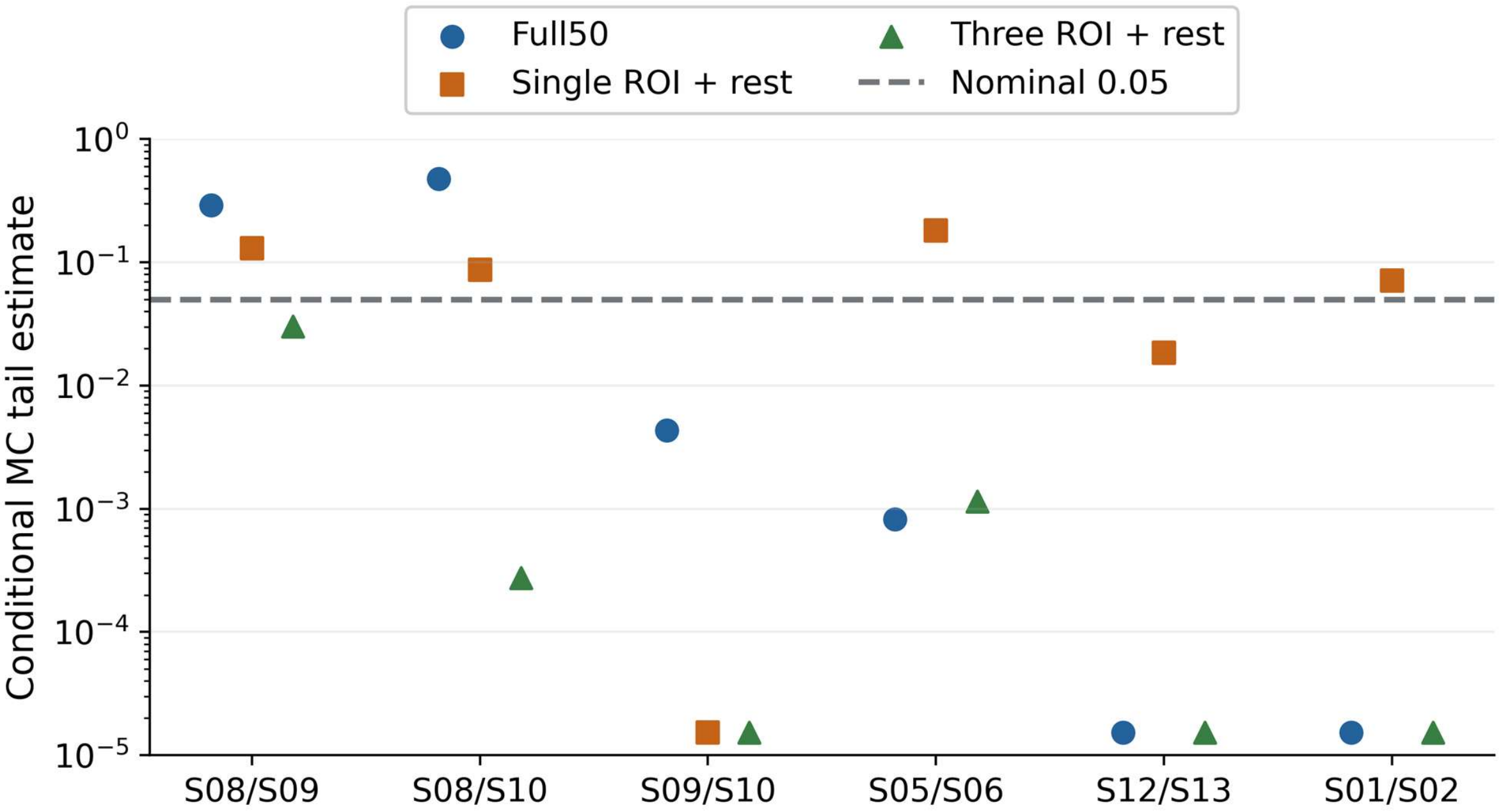

**Figure 3. Fixed-margin conditional tail estimates for six retrospectively selected pairs, using identical Monte Carlo tables for Full50, single ROI and three ROI. Values are unadjusted; the dashed line is the nominal per-test 0.05 level. Zero-exceedance values are plotted at 1/65,537, not zero.**

The noise-law sensitivity analysis highlights the value of explicit calibration. For S09/S10, the separately simulated Dirichlet–multinomial baseline at $D = 1$ gives $p = 1.22 \times 10^{-3}$, increasing to 0.0665 at a hypothetical $D = 1.05$. The fixed-margin estimate is $4.32 \times 10^{-3}$. This controlled example quantifies the influence of additional count variability on inference.

### 3.2. Signal direction and representation

Figure 4 summarizes Full50 rejection rates across the specified grid, with 270 related conditions per mean. For within-ROI transfer, mean rejection rises from 18.7% (JS) and 27.6% ($G^2$) to 57.9% with the matched within filter. For between-ROI transfer, the matched direction achieves 62.8%, compared with 4.73% for the within filter. These contrasts quantify the substantial sensitivity available through correctly specified signal information.

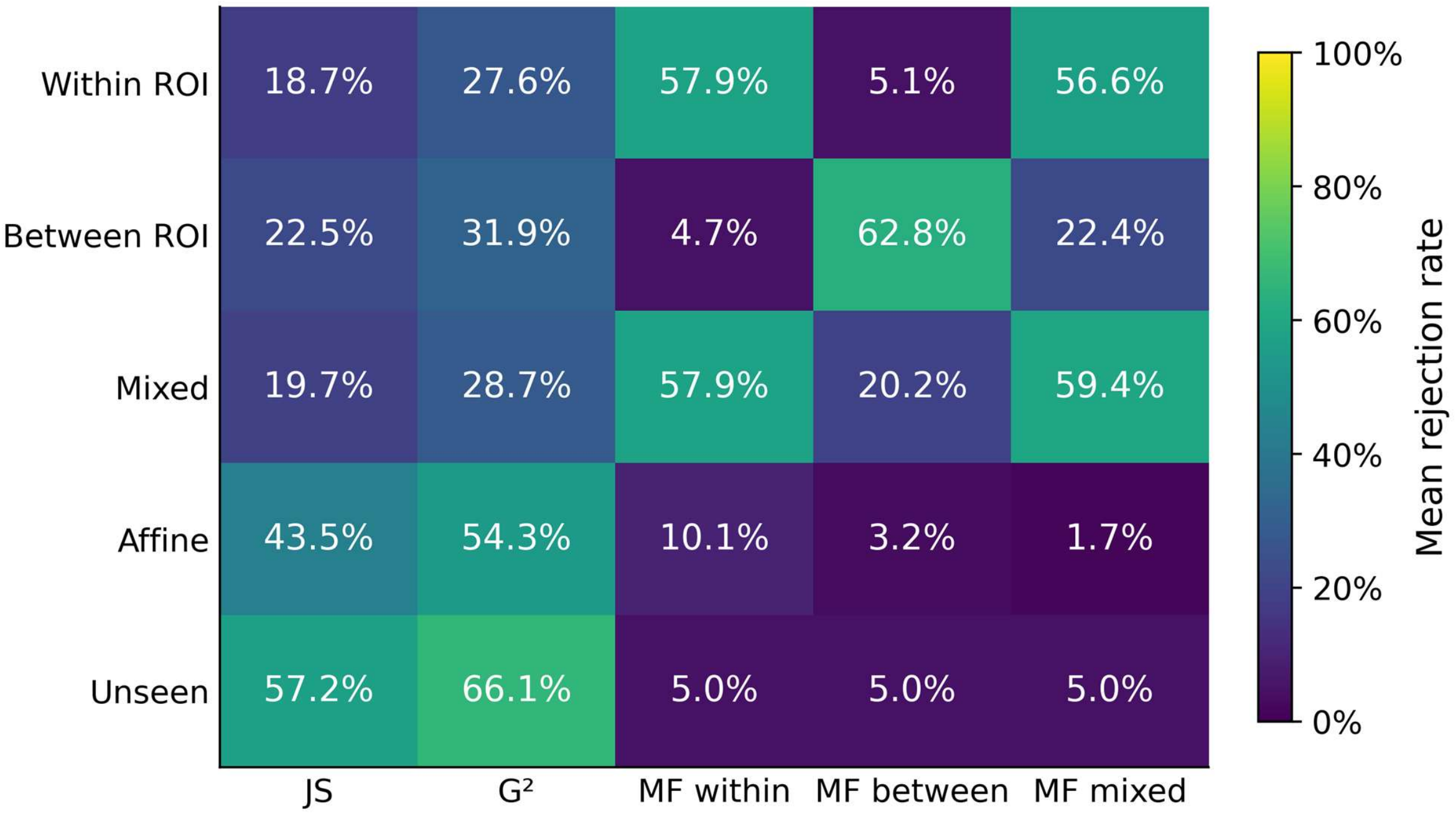

**Figure 4. Dense benchmark: mean rejection rate for Full50 by perturbation and statistic. Each cell averages 270 specified conditions (six sources, five count multipliers and nine amplitudes). Affine denotes an instrument-like nuisance, not a material signal; MF tests are individually calibrated.**

At $s = 1$ and $\varepsilon = 0.08$ for S08/S10, trained-ROI JS detects 535/1,024 within-ROI alternatives compared with 133/1,024 for Full50 JS. The corresponding matched Full50 filter rejects all 1,024. In the between-ROI alternative, the fixed single ROI detects 1,002/1,024, compared with 280/1,024 for Full50 JS (paired difference 70.5 percentage points; Monte Carlo SE 1.45 points). Table 4 reports the discordant outcomes explicitly.

**Table 4. Representative S08/S10 results at $s = 1$, $\varepsilon = 0.08$. Each comparison uses 1,024 identical test tables; MF denotes a matched filter.**

| Alternative | Method A | Method B | Hits A/B | A-only/B-only | A−B (pp) |
| --- | --- | --- | --- | --- | --- |
| Within | Full50 JS | Trained ROI JS | 133 / 535 | 45 / 447 | −39.3 |
| Within | Full50 JS | Full50 MFwithin | 133 / 1,024 | 0 / 891 | −87 |
| Between | Full50 JS | Single ROI JS | 280 / 1,002 | 3 / 725 | −70.5 |
| Between | Full50 MFwithin | Full50 MFbetween | 48 / 1,024 | 0 / 976 | −95.3 |
| Unseen | Full50 $G^2$ | Full50 MFbetween | 1,024 / 57 | 967 / 0 | +94.4 |
| Affine | Full50 JS | Full50 MFwithin | 1,024 / 49 | 975 / 0 | +95.2 |

The unseen redistribution demonstrates a major advantage of retaining the complete channel range: it preserves the probability of every frozen ROI group while redistributing probability between channels. Across all 30 count designs, Full50 JS and $G^2$ each reach 90% at some sampled amplitude. Compressed and directional-filter curves remain below 80% throughout the grid for this alternative. At the original S08/S10 count budget and $\varepsilon = 0.08$, Full50 JS and $G^2$ each detect 1,024/1,024 replicates, compared with 44, 57 and 47 for the three directional scores. The designed challenge identifies spectral changes for which omnibus analysis provides essential complementary sensitivity.

### 3.3. Sampled detection boundaries

The dense count–amplitude maps (Fig. 5) reveal distinct operating regimes: an appropriate ROI concentrates sensitivity to a window-crossing transfer, while full-spectrum omnibus analysis recovers detectability for unseen redistribution. The affine map separately quantifies sensitivity to instrument-like changes. The sampled cells provide explicit design points for choosing a test and count budget.

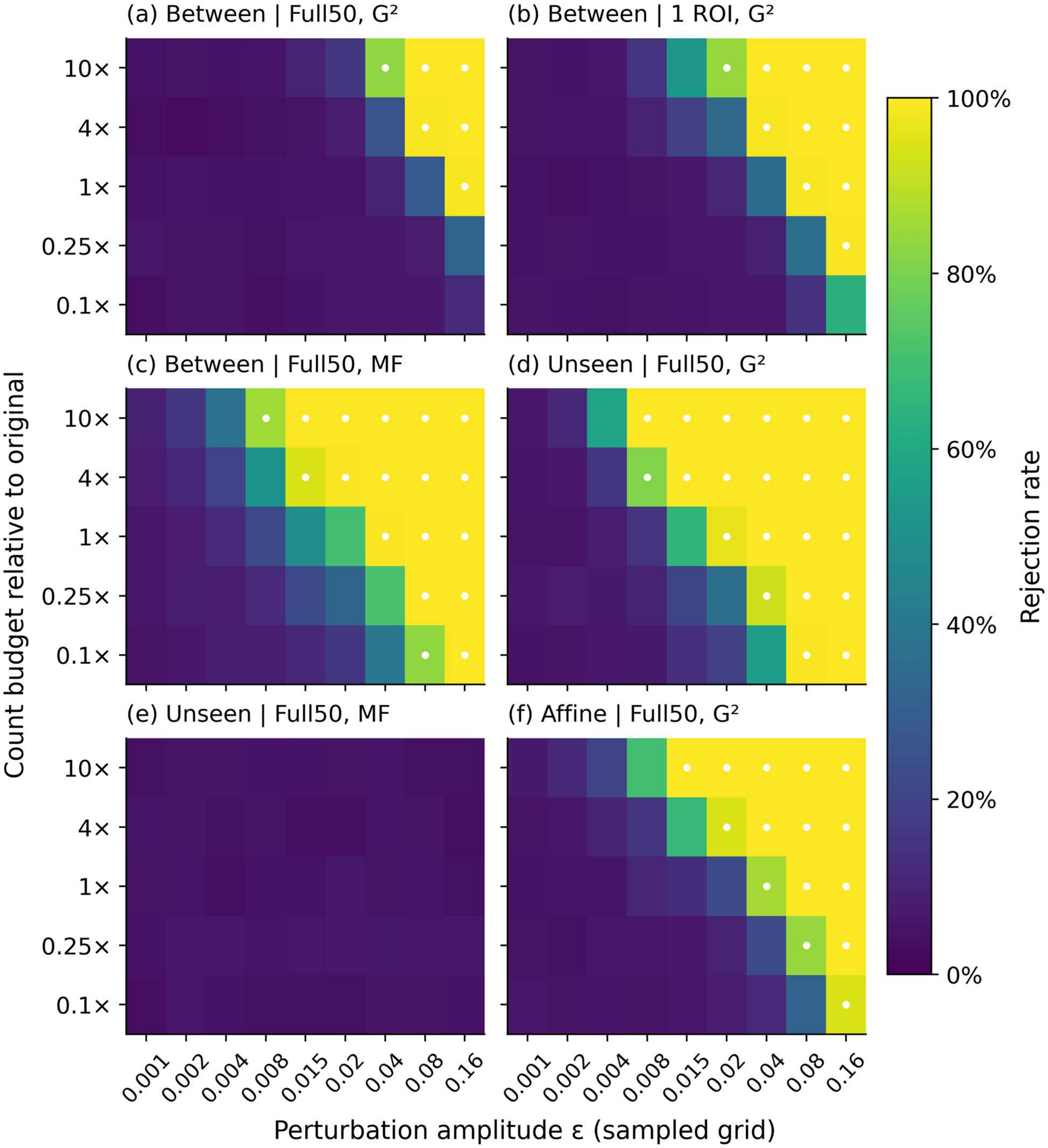

**Figure 5. Representative S08/S10 count-budget–amplitude maps, drawn from the completed dense benchmark. Each cell is the observed rejection rate among 1,024 test count tables using the designated statistic and representation. White markers denote cells reaching 80% power; the axes are discrete sampled settings, not interpolated continuous boundaries. The affine panel is a nuisance-sensitivity control. MF in panels (c) and (e) denotes the between-ROI matched filter.**

Of the 2,400 non-affine curves, 939 (39.1%) reach 80% power and 910 (37.9%) reach 90% at one or more sampled amplitudes. Requiring the pointwise Wilson lower limit to reach the target gives 932 and 901 curves, respectively. The 600 affine-control curves give 193 and 184 point-estimate hits. The aggregate totals are 1,132/3,000 and 1,094/3,000. These counts describe the specified grid rather than the probability of success in future experiments.

**Table 5. Sampled boundary coverage. Each target column lists point-estimate hit / pointwise Wilson-lower-limit hit / point-estimate not reached.**

| Scenario | Curves | 80% target | 90% target |
| --- | --- | --- | --- |
| Within ROI | 600 | 201 / 201 / 399 | 198 / 192 / 402 |
| Between ROI | 600 | 389 / 388 / 211 | 382 / 381 / 218 |
| Mixed | 600 | 289 / 283 / 311 | 270 / 268 / 330 |
| Affine | 600 | 193 / 192 / 407 | 184 / 180 / 416 |
| Unseen | 600 | 60 / 60 / 540 | 60 / 60 / 540 |
| Non-affine subtotal | 2,400 | 939 / 932 / 1,461 | 910 / 901 / 1,490 |
| All | 3,000 | 1,132 / 1,124 / 1,868 | 1,094 / 1,081 / 1,906 |

For S08/S10 unseen transfer at $s = 1$, Full50 $G^2$ increases from 675/1,024 (65.9%, pointwise 95% Wilson interval 63.0–68.8%) at $\varepsilon = 0.015$ to 991/1,024 (96.8%, 95.5–97.7%) at $\varepsilon = 0.02$. Both power targets first occur at $\varepsilon = 0.02$ (Fig. 6). Among all curves, 1,907 show at least one decrease between adjacent estimates, but none recrosses either target after its first observed hit. The results preserve unresolved and nonmonotonic cases instead of imposing an interpolated monotone threshold.

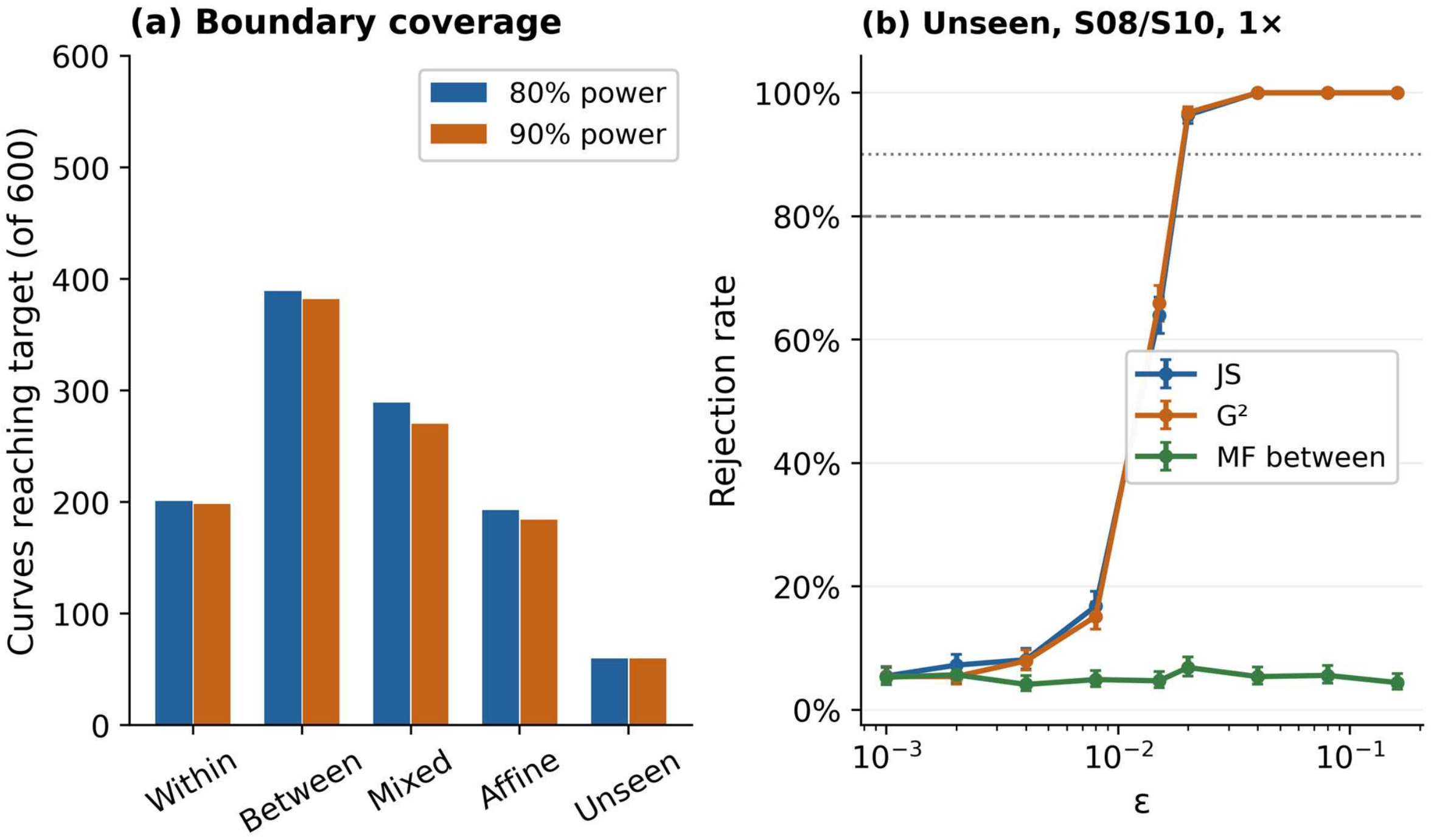

**Figure 6. (a) Number of amplitude curves reaching 80% or 90% power at any sampled amplitude, by alternative (600 curves each). (b) S08/S10 at original count budget under unseen redistribution; pointwise Wilson intervals conditional on calibration. Lines merely connect sampled points. The first sampled $G^2$ hit of both targets occurs at $\varepsilon = 0.02$, preceded by $\varepsilon = 0.015$.**

### 3.4. Null calibration and numerical reproducibility

Of 600 held-out null cells, 500 active test–representation combinations achieve a mean rejection rate of 5.01% (range 3.12–7.52%); 453 pointwise Wilson intervals include the nominal 5% level. The remaining 100 structurally invariant directions give zero conservative rejection (Fig. 7). Independent score replay and fresh sampling further establish numerical reproducibility under the specified generators, as detailed in Supplementary Section S4.

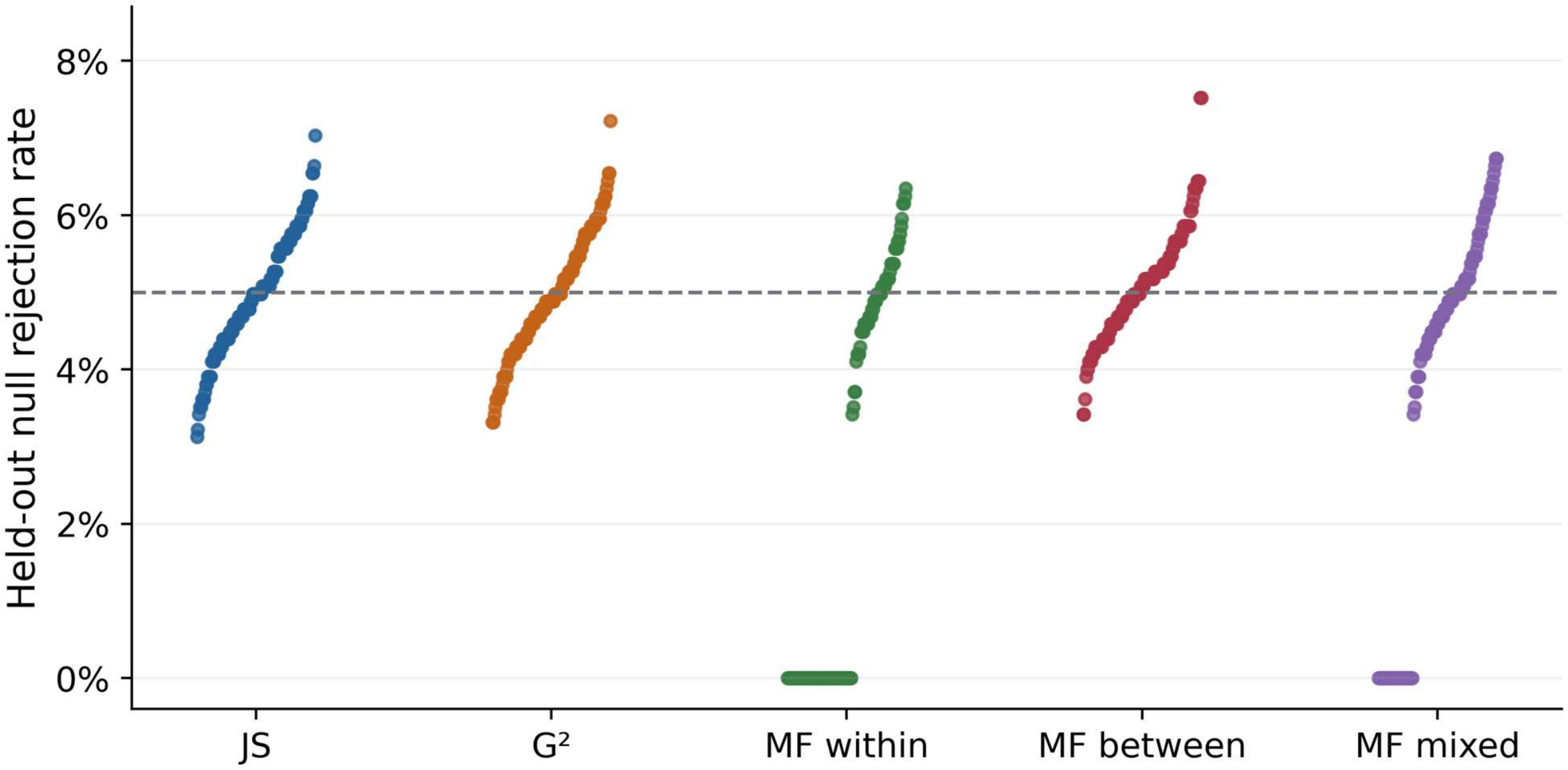

**Figure 7. Conservative held-out null rejection rates by statistic (120 cells per statistic). Points are sorted within each statistic for readability. The structural zero directions in the matched-filter family are retained at zero. The dashed line is nominal $\alpha = 0.05$; cells share calibration and source templates.**

### 3.5. Nuisance sensitivity

For S08/S10 at $s = 1$ and $\varepsilon = 0.08$, affine deformation produces 1,024/1,024 Full50 JS and $G^2$ rejections. Mean-token TV for affine, unseen and within transfer is $2.34 \times 10^{-2}$, $1.67 \times 10^{-2}$ and $2.80 \times 10^{-3}$, respectively. TV therefore provides an additional quantitative scale for comparing these amplitude definitions. The affine result demonstrates the sensitivity of omnibus analysis to instrument-like spectral changes, motivating explicit nuisance characterization alongside the detection target.

The measured S01 transfer study provides complementary evidence: the wing-trained affine fit decreases right-wing KL by 78.4%, compared with 10.4% on central transfer. Adding nuisance proxies improves the training-wing fit but worsens transfer. The untransformed right-wing spectrum provides the better central reference in all 81 related settings (Supplementary Fig. S3). These results identify a practical need to validate instrument-response models across the scan rather than optimize the fitting region alone.

### 3.6. Count efficiency and the influence of weighting

The four-budget comparison identifies a substantial statistical-efficiency advantage for $G^2$: 174 of 1,440 paired tests favor $G^2$ after Holm adjustment, with no significant reverse case and 1,266 inconclusive comparisons. The advantages comprise 128 non-affine conditions and 46 affine controls (Supplementary Fig. S4). For 288 paired non-affine count curves, $G^2$ reaches 80% at a lower tested count multiplier in five cases and uniquely reaches it in 17; the corresponding counts for 90% are three and 19. In both comparisons, the remaining curves either share the first sampled hit or remain below the target. Held-out null behavior and full count-boundary results are given in Supplementary Table S2 and Figs. S5 and S8.

The S05/S06 between-ROI case at $\varepsilon = 0.08$ illustrates the magnitude of the attainable gain. $G^2$ reaches both power targets at the lowest tested count multiplier, 0.1, in all four representations. Single-ROI JS first reaches the targets at 3, a 30-fold separation between sampled count multipliers. Full50 JS remains below both targets throughout this count grid (Supplementary Fig. S6).

The targeted weighting ablation reproduced the archived JS/$G^2$ scores and decisions exactly. For S05/S06 at $0.1\times$ counts, the fixed single ROI gives 104, 222, 1,024 and 1,024 rejections for equal JS, row-total-weighted JS, mixture-weighted JS and $G^2$, respectively. The isolated mixture-weight and row-total-weight gains are 89.8 and 11.5 percentage points; both survive Holm correction across the 1,080 non-null contrasts. Mixture-weighted JS and $G^2$ reject all test replicates at every sampled multiplier for this example (Fig. 8).

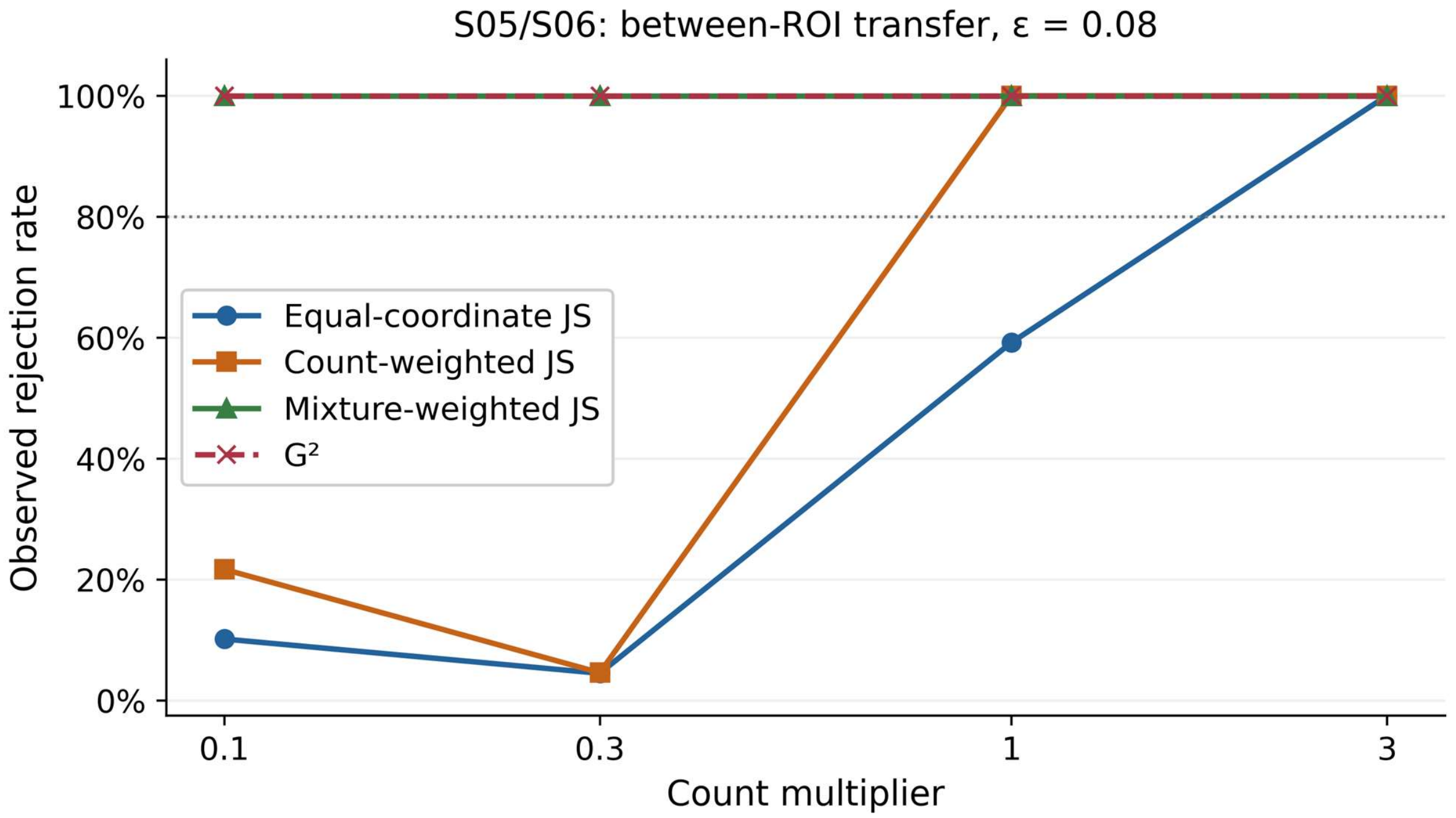

**Figure 8. Targeted weighting ablation for S05/S06, between-ROI transfer at $\varepsilon = 0.08$, fixed single ROI plus complement. Each sampled point uses the same 1,024 archived-design replicates for all four tests. Mixture-weighted JS and $G^2$ overlap at 100% for the four count multipliers. The lines connect discrete sampled settings; they do not establish continuous count limits.**

The comparison identifies count imbalance as a particularly valuable diagnostic for choosing a test. At original counts, changing the mixture weights for S05/S06 gives a mean gain of 38.4 percentage points across 16 non-affine scenario–representation cells, compared with 9.15 points from row-total weighting at equal mixture weights. The other five source designs show mixture-weight gains between 0.00 and 0.09 point (Supplementary Fig. S9). This contrast localizes the large mixture-weighting advantage to the severely imbalanced design and provides a concrete diagnostic for assessing the statistical value of weighting.

## 4. Discussion

### 4.1. Information retention, test dimensionality and imbalance

Full-spectrum acquisition retains the option to compute any coarser deterministic partition and supports complementary decision rules. The finite-count results identify how test dimensionality affects the use of this information. At equal probabilities, the local large-count approximation to the per-row mean JS is $(K - 1)(1/nA + 1/nB)/8$, with $K$ positive-support bins. For $G^2$ under suitable large-count conditions, the null width is of order $\sqrt{(2\nu)}$, where $\nu$ is the sum of the per-row homogeneity degrees of freedom. A targeted statistic can concentrate signal relative to the fluctuations of a broad test. This mechanism motivates direct finite-count calibration, particularly for sparse channels.

The distinction between acquisition and analysis suggests an efficient strategy: retain the complete recorded channel range, then select tests that exploit the anticipated change. In the S09/S10 analytic example (Supplementary Section S5), ROI compression preserves much of the population likelihood-ratio signal while reducing the nominal dimensionality. The unseen control demonstrates the complementary value of the full spectrum for changes that preserve every selected ROI total.

The count-weighting mechanism follows directly from $G^2{}_t = 2N_t\, Jw_t(P_t,Q_t)$. Under a local small-difference expansion around a common positive probability vector, $Jw_t$ is approximately $w_t(1 - w_t)/2$ times the Pearson quadratic form of the probability difference. The effective local $G^2$ weight is thus proportional to $nA_t\, nB_t/N_t$. At the particularly sparse S05 coordinate at $s = 0.1$, A has 11 counts and B has 154,833; the relative factor $4w_t(1 - w_t)$ is about $2.84 \times 10^{-4}$. Mixture weighting consequently reduces the influence of this extremely imbalanced comparison. The targeted ablation provides direct finite-count support for this interpretation, complementing the local expansion. The operational comparison separates the two implemented weighting choices; mixture weighting also modifies effective coordinate emphasis.

## 4.2. Choosing a test and interpreting its detection boundary

The directional and omnibus tests supply complementary sensitivity. With a validated signal direction, the directional filters concentrate statistical evidence efficiently; for unexpected redistributions, the omnibus tests retain access to changes outside the template family. The benchmark quantifies these operating regimes and their susceptibility to instrument-like deformation. Combining individually calibrated decisions calls for joint calibration, as illustrated by the separate template-bank benchmark.

A practical analysis workflow follows from the detection maps: retain the original spectra, specify the target difference and plausible instrumental disturbances, calibrate candidate tests at the anticipated counts, and select a test using its sampled operating characteristics. ROI analysis offers efficiency for known window-crossing transfers; directional filters exploit validated signal templates; full-spectrum omnibus tests provide broad sensitivity to less predictable changes. TV, the distribution of counts and the affected spectral regions jointly characterize the detection task. The count and amplitude maps provide a quantitative basis for this choice.

## 4.3. Scope, measurement uncertainty and relation to earlier work

The quantitative operating characteristics are conditional on the empirical pooled templates, fixed row totals and independent multinomial generator. The archival campaign provides experimentally grounded count heterogeneity; specimen and acquisition identities, angle and MCA energy calibration, and exposure normalization remain incompletely recovered at the scan level. Accordingly, the comparisons use original export coordinates and channel indices, and the six related pair templates characterize this archive rather than independent repeat measurements. The reported Wilson intervals and paired Monte Carlo errors describe evaluation variability conditional on calibration. Application to a calibrated instrument can extend the framework to detector response, background, overdispersion, scan correlations, charge-normalized absolute yield and calibration uncertainty. The measured-pair diagnostics and the targeted weighting extension are exploratory analyses of the same archive; the latter establishes same-seed numerical parity. The first-hit grid boundaries, including the 30-fold sampled count-multiplier separation, quantify synthetic spectral-shape sensitivity under the specified alternatives. The boundary estimates concern synthetic spectral-shape changes; translating them into physical detection limits or dose savings requires independently calibrated measurements and a physical response model. Pointwise intervals do not provide simultaneous confidence bands or include calibration-threshold uncertainty.

The previously published GaAsSb structural characterization [11] provides the material context for these recovered spectra. Structural RBS/C interpretation depends on scattering and dechanneling physics and measurement geometry [16]. The operating maps developed here provide a statistical foundation for subsequent calibrated material-sensitive forward analyses, in which a physical response and independently characterized measurement variability link spectral-shape detectability to composition, strain or disorder.

The principal contribution of this study is a unified count-matched characterization of spectral-shape detection in RBS/C, spanning measured representation-dependent inference, systematically sampled power boundaries, count efficiency and signal-direction mismatch. Building on established advances in multidimensional spectral analysis and statistical decision theory [2–10,12–15], it makes the trade-offs quantitatively accessible for scan-coordinate–channel data. The measured and simulated results identify complementary regimes of ROI, directional and omnibus analysis, and the weighting ablation reveals how severe count imbalance can be addressed within the decision statistic itself. This practical link between experimental count distributions and statistical method selection is the central advance.

## 5. Conclusions

This work establishes a quantitative framework for exploiting complete RBS/C spectra through count-matched, signal-dependent statistical analysis. The measured fixed-margin comparison demonstrates the power of selecting an appropriate spectral representation. A benchmark of 3,000 power curves maps operating regimes across count budget and perturbation amplitude, with 939 and 910 non-affine curves attaining sampled 80% and 90% detection targets. Matched filters concentrate sensitivity to known changes, whereas full-spectrum omnibus tests reveal unexpected redistribution and instrument-like deformation. In a severely imbalanced count design, mixture weighting recovers the detection power of the likelihood-ratio test. Together, these results show how retaining the recorded spectrum and selecting the decision statistic can increase statistical efficiency without changing the underlying measurement data. The framework supplies a practical basis for conditional spectral-shape detection and the design of future calibrated RBS/C analyses.

Building on this framework, a dedicated RBS/C analysis library and application programming interface (API) would provide standardized ingestion of scan-resolved MCA spectra, calibrated comparison of full-spectrum and ROI-based tests, and quantitative estimation of count requirements and sampled detection limits. Such a resource could bring statistically informed acquisition planning and analysis directly into routine RBS/channeling experiments.

## Declaration of competing interest

The authors declare that they have no known competing financial interests or personal relationships that could have appeared to influence the work reported in this paper.

## Declaration of generative AI and AI-assisted technologies in the manuscript preparation process

The authors acknowledge the contribution of ChatGPT (OpenAI; Astra, the author-reported research-phase model designation, and GPT-6.2 for the present revision) and Codex CLI (OpenAI) to research planning, statistical method development, numerical implementation and verification, data visualization, interpretation support, and manuscript organization, drafting and editing. The authors retain responsibility for the scientific decisions, verification of the results and final content of the article.